\documentclass[runningheads]{llncs}
\usepackage[year=2026,ID=*****]{eccv}

\usepackage{eccvabbrv}
\usepackage[accsupp]{axessibility}
\usepackage{orcidlink}

\usepackage{soul}

\usepackage{hyperref}

\usepackage{amsmath,amsfonts,bm}
\usepackage{dsfont}

\def\eqref#1{equation~\ref{#1}}

\def\1{\bm{1}}

\DeclareMathAlphabet{\mathsfit}{\encodingdefault}{\sfdefault}{m}{sl}
\SetMathAlphabet{\mathsfit}{bold}{\encodingdefault}{\sfdefault}{bx}{n}

\usepackage{url}
\usepackage{amsmath}
\usepackage{booktabs}

\usepackage{graphicx}
\usepackage[font=small,skip=0pt]{subcaption}
\usepackage{balance}
\usepackage{wrapfig}
\usepackage{float}

\usepackage[capitalize]{cleveref}

\usepackage{amssymb}

\usepackage[english]{babel}
\usepackage[autostyle, english = american]{csquotes}
\MakeOuterQuote{"}

\begin{document}

\title{Km-scale weather forecasts \\in regions with little to no data}

\titlerunning{\\}

\author{Björn Lütjens\inst{1,*}\orcidlink{0000-0002-1616-4830} \and
Paolo Giani\inst{2}\orcidlink{0000-0002-2538-3082} \and
Campbell D Watson\inst{1}\orcidlink{0000-0003-3029-9069} \and
Sujit Roy\inst{3,4}\orcidlink{0000-0002-8186-6361} \and
Johannes Jakubik\inst{1}\orcidlink{0000-0002-6235-0300} \and
Ildar Khabibrakhamanov\inst{1} \and
Juan Bernabé-Moreno\inst{1}\orcidlink{0000-0002-7786-2683} \and
Rahul Ramachandran\inst{4}\orcidlink{0000-0002-0647-1941} \and
Johannes Schmude\inst{1}\orcidlink{0000-0003-0908-1102}
}

\authorrunning{Lütjens et al.}

\institute{IBM Research \and
Massachusetts Institute of Technology \and
The University of Alabama in Huntsville \and
NASA Marshall Space Flight Center\\%
$^*$\email{lutjens[at]ibm[dot]com}}

\tolerance=1600

\maketitle

\begin{abstract}
Physics-based models that explicitly resolve convection at km-scale (1-10km) are essential to forecasting extreme weather. Emulating these models with machine learning (ML) improves the mean skill and computational cost of regional weather forecasts, but ML training requires km-scale (re-)analysis datasets that are unavailable across much of the world. So, km-scale emulators only exist in a few regions. We propose a km-scale emulator that can generalize outside of its training region. In a ``zero-shot'' setting the emulator has never seen the test regions during training and can simulate mesoscale atmospheric phenomena, match a weather model's (HRRRv1) mean surface forecasting skill, and resolve mountain winds better than most global ML weather emulators (represented by ERA5). In a ``few-shot'' setting in which limited km-scale reanalysis data over the test regions is available, we show that pretraining on other regions can reduce data requirements by up to 97\% in comparison to training a region-specific emulator from scratch. We achieved these results by pretraining our emulator, Prithvi-WxCv2, on randomly sampled tiles from km-scale WRF data in North and South America, replacing lat-lon encodings with boundary forcings, and introducing a hemisphere flip augmentation. Our results demonstrate that emulators can learn internal representations of atmospheric dynamics that generalize to a new region -- even across hemispheres -- taking a step towards km-scale forecasts anywhere in the world.

\end{abstract}

\section{Introduction}
Km-scale models provide some of the best weather forecasts of extreme winds or rain, making them essential to modeling riverine flooding, renewable power generation, or wildfire propagation~\cite{james22hrrreval,ahlgrimm26icond2winds,coen13wrffire}. Resolving all vertical levels of the atmosphere at km-scale (1--10km), however, is computationally so expensive that operational forecasts are only available over selected regions~\cite{prein26iconkmscale}.
For forecasting global weather patterns, machine learning (ML) emulators are faster and even more accurate than physics-based models~\cite{weyn19weatherml,lam23graphcast,lang26aifscrps,alet26wnc}, but they underpredict extremes partially due to being trained on the lower-resolution 25km ERA5 reanalysis dataset~\cite{zhang26physicsoutperformsai}.
Training ML emulators instead on km-scale reanalysis datasets enables more accurately resolved extremes~\cite{dorenkamper20windatlas,dominguez24saagera5,abdi26hrrrcast}, but this data only exists in a few regions.
As a result, both km-scale physics- and ML-based forecasts of extreme weather are still inaccessible to many regions worldwide. This motivates our core research question: can machine learning emulate km-scale atmospheric dynamics in data-limited regions by learning the underlying dynamics from other regions?

Many regional weather centers have trained ML emulators of their km-scale models, but focused their design on temporal generalization, leaving region-generalization unaddressed~\cite{xu25yinglong,banomedina25ai6km,adamov25norwayswiss,abdi26hrrrcast,pathak26stormcast,nipen26bris,niu26hitslpips,larsson26crpslam}. Training each emulator requires a specific data type over the target region -- km-scale, temporally-snapshot, vertically-resolved, 3-20 year $\text{(re-)}$analyses -- that can cost many months of compute to generate~\cite{dominguez24saagera5}, tera- to petabytes of storage~\cite{rasmussen23conus404}, and need a regionally tuned physics-based model~\cite{rahimi22wusera5}, making it impractical to assume
existence thereof in all regions worldwide. Only one work evaluated whether a km-scale ML emulator can generalize to an area that was unseen during training,
but reports substantially larger forecast errors there~\cite{nipen26bris,nipen26brispresentation}. In principle, however, atmospheric dynamics are governed by the same equations of state across the globe~\cite{skamarock19wrfv4}, up to the tuning of parametrizations~\cite{chinta21wrfparametrizations}, giving hope that ML emulators can generalize across regions.
Region-generalization has been demonstrated in statistical downscaling and Earth observation~\cite{meyer21regiongeneralization,rolf24satelliteposition,harder26regiongeneralization}, and related questions occur in km-scale dynamical downscaling emulators~\cite{lopezgomez25downscaling,schmidt25downscalegermany,sha26ncarlam}, region-masking approaches in foundation models~\cite{bodnar25aurora,brenowitz25cbottle,schmude24prithviwxc}, or direct observation prediction~\cite{alexe24graphdop,allen25dop,zhao26obscast}. Nevertheless, how to successfully generalize emulators of km-scale atmospheric dynamics to regions that are unseen during training has remained an unanswered problem.

\begin{figure}[t]
    \centering
    \includegraphics[width=0.98\linewidth]{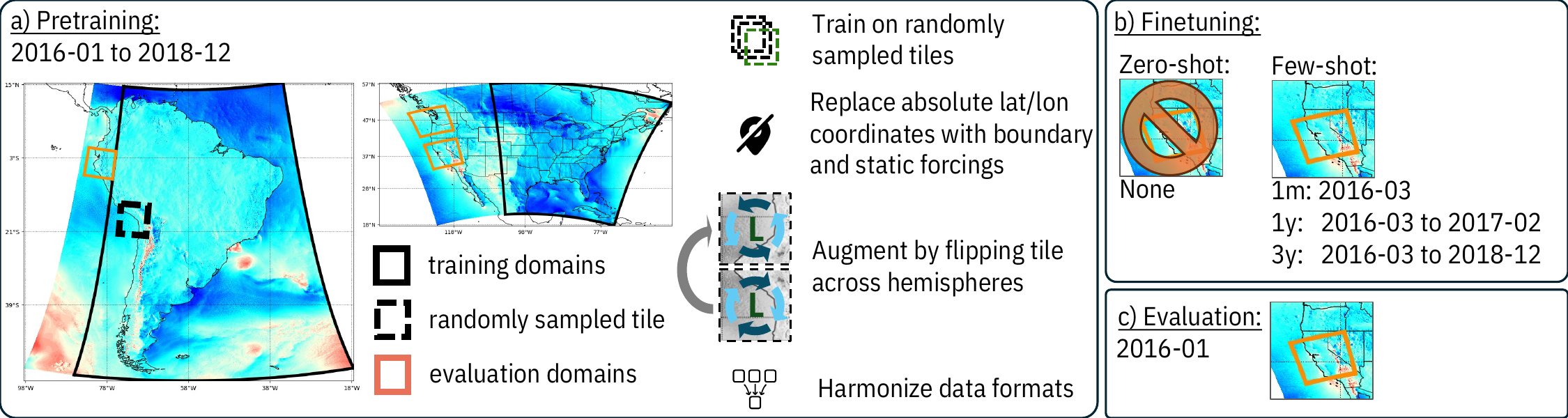}
    \caption{\textbf{Multi-region pretraining and evaluation.} The emulator is pretrained on South America and the Eastern US over Jan. 2016 to Dec. 2018, while withholding the Western US (a). To encourage the emulator to learn atmospheric dynamics that generalize across regions, we train on tiles that are uniformly sampled across area, replace global position encodings with boundary and static forcings, and introduce a hemisphere flip augmentation. After training, we evaluate the emulator in zero- and few-shot settings (b) on forecasting weather in regions that were unseen during training (e.g., Jan. 2016 California in c)).}
    \label{fig:multi_region_pretrain}
\end{figure}

Here, we propose a globally applicable approach to creating km-scale weather forecasts in new regions, illustrated in~\cref{fig:multi_region_pretrain}. Our emulator, called Prithvi-WxCv2, autoregressively predicts 4km, 3-hourly, vertically-resolved atmospheric fields within limited area tiles while incorporating boundary conditions, conceptually similar to~\cite{kossaifi26atlas,sha26ncarlam}. To enable region-generalization, we combine three approaches:
First, we intend to limit regional overfitting by training on 192$\times$192px tiles that are uniformly sampled across area from random-access data stores (e.g., zarr, NetCDF), so nearly every sample is unique~\cite{lutjens25meltwaterbench}.
Second, we omit global position encodings (e.g., latitude and longitude), because emulators have been shown to infer regional characteristics from them rather than physical descriptors (e.g., elevation, solar declination angle)~\cite{hover26spatialoverfit}.
Third, we introduce a hemisphere flip augmentation that may invert each sampled tile along the north-south direction to improve generalization across hemispheres, detailed in~\cref{app:hemisphere_flip_augmentation}.

We train and evaluate our emulator on 4km reanalyses over South America (saag-era5) and the contiguous United States (conus404), both generated by NCAR with ERA5-forced Weather Research and Forecasting models (WRFv4.1.5 and v3.9.1, respectively)~\cite{dominguez24saagera5,rasmussen23conus404,skamarock19wrfv4}.
We chose datasets from the same model family and further harmonized them,
such that our evaluation assesses region-generalization instead of generalization across model dynamical cores, parametrizations, or grids (see~\cref{sec:bcs}).
Our emulator's architecture is based on an MSE-optimized vision transformer (ViT)~\cite{dosovitskiy21vit} that we extended with elements from~\cite{kossaifi26atlas,bodnar25aurora,sha26ncarlam,lang26aifscrps,peebles23dit,schmude24prithviwxc}. Notably, we include boundary conditions~\cite{sha26ncarlam,abdi26hrrrcast} via a multi-scale encoder-decoder~\cite{kossaifi26atlas} and cross-attention~\cite{chen21crossattention}, and quantify the contribution of our architectural choices in~\cref{sec:architecture_ablations}.
The final architecture is depicted in~\cref{fig:model_architecture} and a list of inputs and outputs in~\cref{tab:input_output_vars}.

The emulator achieves surface RMSE growth that is comparable to or better than an operational km-scale physics-based model in a zero-shot or few-shot setting, respectively, and can reduce the requirement for km-scale reanalysis data from the target region (henceforth, region-specific data) by over 97\%. Finally, multiple case studies demonstrate that the zero- and few-shot emulators can resolve complex wind patterns and frontal systems.

\section{Results}
\subsection{Multi-region pretraining reduces region-specific data requirements}
\label{sec:few-shot}
In our few-shot experiment, we ask ``Can using a pretrained emulator reduce the amount of region-specific data required for training a km-scale emulator in a new region?'' To answer it, we first pretrain our emulator over three years (2016-01-01 to 2018-12-31) on South America and the Eastern US, holding out the Western US and the western edge of the South America domain, as visualized in~\cref{fig:multi_region_pretrain}.
Then, we choose a held out region of interest, in particular the depicted 192$\times$192px tile in California, and create few-shot emulators by finetuning the weights of the pretrained emulator over this tile with either 1 month (2016-03), 1 year (2016-03 to 2017-02), or $\approx$3 years (2016-03 to 2018-12) of data.
For comparison, we train region-specific emulators that use the same transformer architecture but are initialized from scratch and only trained on the California tile. This region-specific setup is comparable to the approach many regional weather centers take~\cite{adamov25norwayswiss,abdi26hrrrcast}, and was used for most of our architecture ablations in~\cref{sec:architecture_ablations}, giving it a minor advantage. We evaluate the few-shot and region-specific emulators on one withheld month (2016-01), leaving another month (2016-02) unused to avoid autocorrelation between splits, and use the conus404 reanalysis as initial conditions and targets.

\begin{figure}[t]
    \centering
    \includegraphics[width=0.98\linewidth]{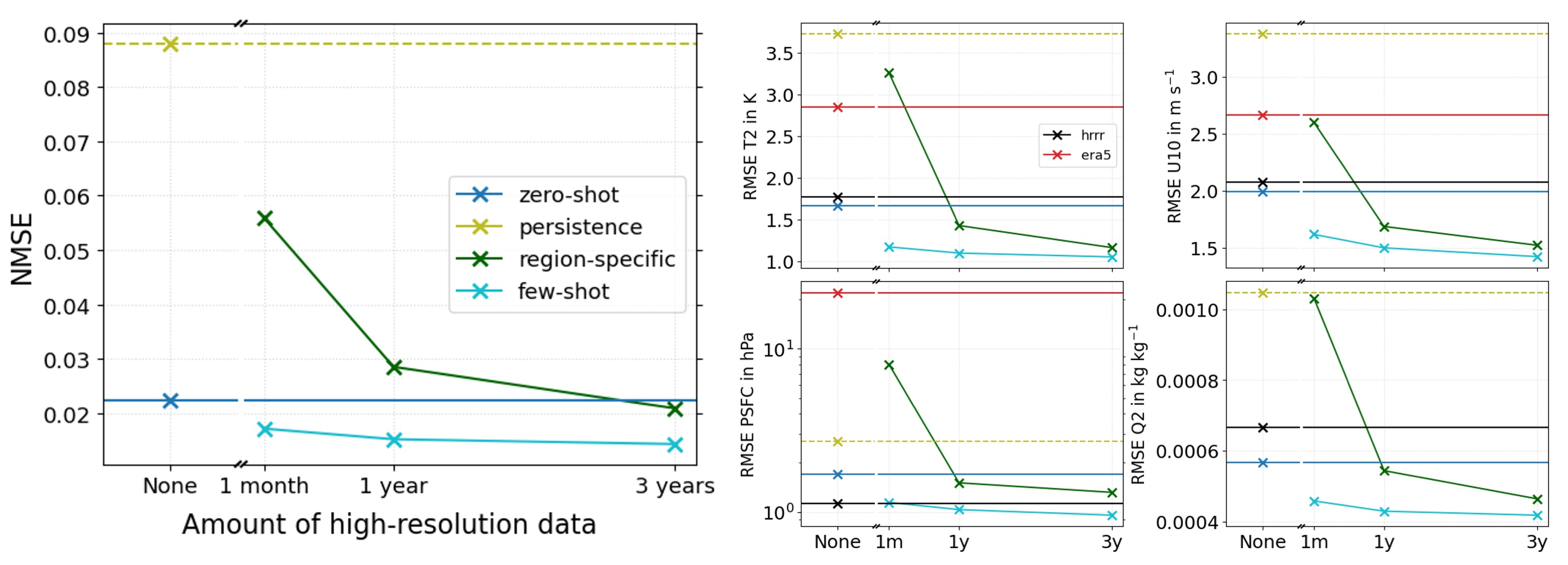}
    \caption{\textbf{Region-specific data requirements.} The left plot shows the 3hr-ahead forecasting skill for California weather as a function of the amount of region-specific data over California that is used for finetuning. The zero-shot (blue) and few-shot (cyan) emulators are comparable to an emulator that was trained from scratch on $\approx$3 years of California data (region-specific in green) while having been finetuned on zero or only 1 month of California data. All emulators improve over an identity mapping (persistence in light-olive). The right plots show the 12hr-ahead root mean square error (RMSE) of multiple surface variables -- also in comparison to the RMSE between ERA5 and conus404 (red) and between HRRR forecasts and analysis (black).}
    \label{fig:data_requirement}
\end{figure}

\Cref{fig:data_requirement}-left shows that the 3-year trained region-specific emulator is outperformed by the few-shot emulator after a single month of region-specific data. This implies that our multi-region pretraining process can reduce the requirement for region-specific data by over 97\% if the goal is to match a 3-year region-specific emulator's deterministic 3hr-ahead forecasting skill (see~\cref{eq:skill}) over California in 2016-01.
In many cases, task-specific ML models start outperforming finetuned foundation models once sufficient task-specific data is available, but~\cref{fig:data_requirement}-left shows that this is not yet the case even when three years of region-specific data in California are available.

We repeated this experiment over a longer evaluation period (Jan 2021 to Dec 2021) in a second region (Pacific Northwest), training region-specific and few-shot emulators with up to five and a half years of data, and observe similar trends as detailed in~\cref{app:data_requirement_juan_de_fuca}.

Besides the improvements in forecasting skill or data requirements, the pretrained emulator can also offer computational cost savings during finetuning. In particular, the learning curve in~\cref{fig:finetuning_epochs} shows that when finetuning the 3-year few-shot emulator, a single training epoch is sufficient to outperform a 3-year region-specific emulator that is trained until convergence (101 epochs).

\subsection{Km-scale emulators can generalize to new regions without any region-specific data}\label{sec:zero_shot}

For the zero-shot setting, we remove the assumption for region-specific data and test if a km-scale emulator can generalize to previously unseen regions without any finetuning.
\Cref{fig:data_requirement}-left shows that the zero-shot emulator that was only trained on the Eastern US and South America outperforms an emulator that was trained on one year of region-specific data in California, in terms of 3hr-ahead forecasting skill.
The zero-shot emulator also improves over a persistence forecast that assumes a 3-hourly static atmosphere. These results imply that the emulator has learned an internal representation of atmospheric dynamics that generalizes to a new region.

\begin{figure}[t]
    \centering
    \includegraphics[width=1.\linewidth]{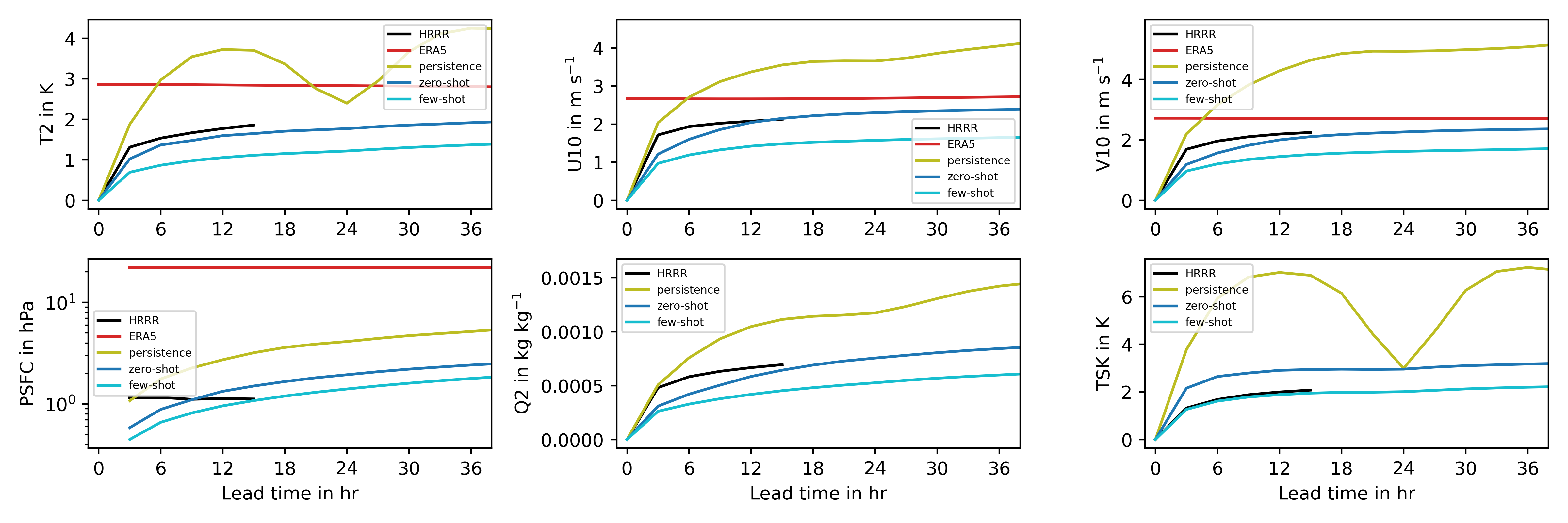}
    \caption{\textbf{Forecasting skill.} The plot shows the RMSE of forecasts from the zero-shot (blue) and 3-year finetuned (cyan) emulators
    for a selection of surface variables as a function of lead time with respect to targets from the conus404 data, averaged over all 3hr snapshot initial conditions in Jan 2016 over a fixed tile in California. We also plot the RMSE of a persistence forecast (olive) and ERA5 surface variables (red, unavailable for Q2 and TSK) with respect to conus404. The operational forecasts from HRRRv1 (black) are plotted as RMSE with respect to the HRRR analysis.}
    \label{fig:rmse_over_leadtime}
\end{figure}

We also compare the zero-shot emulator's forecast of surface variables with a weather model (HRRRv1) that was operationally used in California in Jan 2016.
Following the methodology in~\cite{lam23graphcast}, we initialize and evaluate the emulator on the conus404 reanalysis and evaluate HRRRv1 forecasts on the HRRRv1 analysis. As opposed to evaluating both forecasts against the conus404 reanalysis, this avoids penalizing HRRRv1 for differences from conus404 -- both of which are products with biases towards observations.
We compute the pixelwise RMSE for each forecast, averaged over initial conditions in Jan 2016, and then compare them in terms of RMSE growth over lead time.
\Cref{fig:rmse_over_leadtime} shows that the zero-shot emulator has RMSE growth that is comparable to HRRRv1 on most surface variables. Moreover, for over 24 hours, the zero-shot emulator stays closer to the conus404 reanalysis than ERA5, which is representative of the best global AI weather emulators (GraphCast~\cite{lam23graphcast}, FGN~\cite{alet25fgn}, etc.). Overall, this shows that the zero-shot emulator creates skillful forecasts in a region that was never seen during training.

The zero-shot emulator can learn internal representations of atmospheric dynamics that also generalize across hemispheres: in particular, adding data from the Southern Hemisphere (South America) to the training set (Eastern US) improves 3hr-ahead forecasting skill by 9\% in a region in the Northern Hemisphere (California, January 2016), as detailed in~\cref{app:extended_ablations}.
Moreover, activating our hemisphere flip augmentation, which randomly flips training tiles across hemispheres, further improves 3hr-ahead forecasting skill in California by 10\% and prevents upper-level winds from overfitting on the larger Southern Hemisphere domain, as detailed in~\cref{app:hemisphere_flip_augmentation}.

\subsection{Case studies: Frontal system and terrain-induced winds}\label{sec:case_study}
\begin{figure}[t]
    \centering
    \includegraphics[width=1.\linewidth]{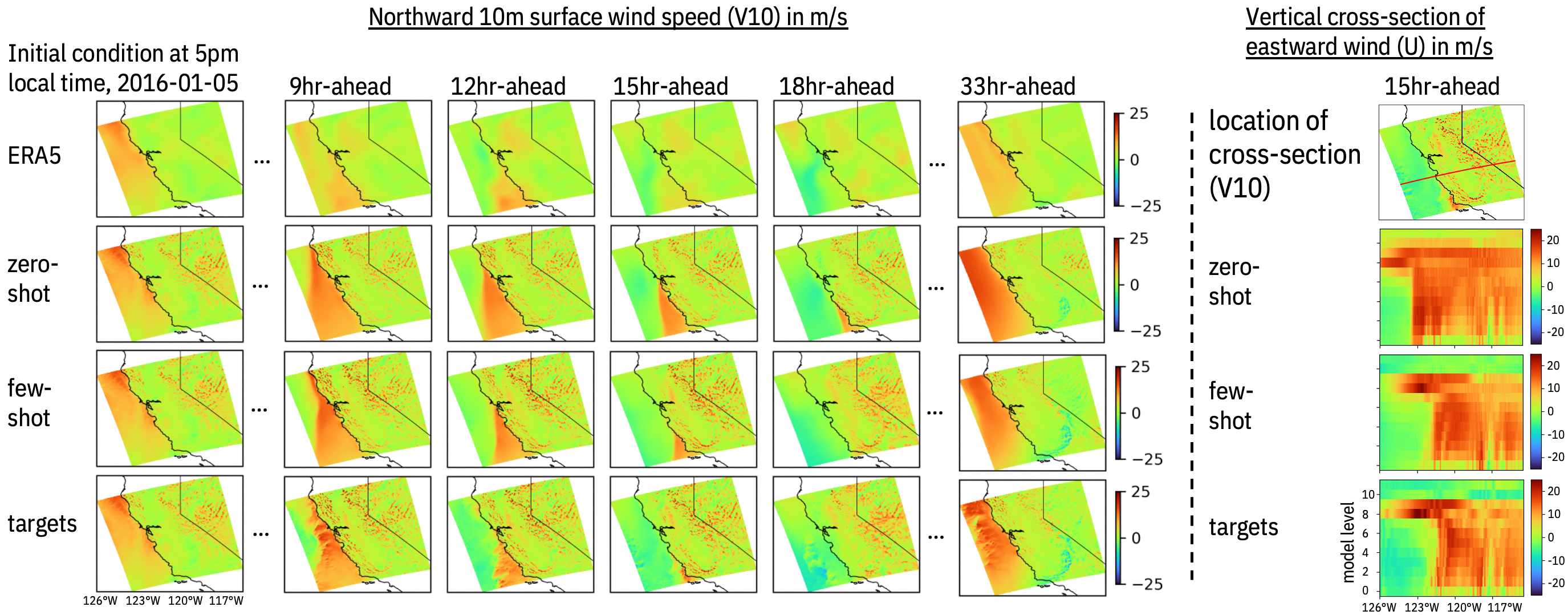}
    \caption{\textbf{Cold front case study.} We visualize an eastward-propagating cold front over California in terms of northward 10m surface wind speeds (left plots) and vertical cross-sections of the eastward wind speed (right plots). The zero-shot emulator (2nd row) has not seen California during training, but resolves orographic winds (red-speckled pattern over mountains) more sharply than ERA5, which represents the theoretical performance bound of most global ML weather emulators (1st row). The cold front in the conus404 targets (4th row) is visible in the zero-shot emulator's surface and vertical structure (sharp yellow-red transition). Finetuning the emulator on $\approx$3 years of California weather (3rd row) improves the sharpness and propagation speed of the cold front, but convective cells are oversmoothed in both cases.}
    \label{fig:casestudy_calitile_20160501}
\end{figure}

Our first case study investigates a low-pressure frontal system over California. These systems often bring convective rain and high winds over complex terrain that is underresolved in global reanalyses.
Indeed, the global 25km ERA5 reanalysis shows weaker orographic winds than our targets (red speckle in conus404) for the cold front in~\cref{fig:casestudy_calitile_20160501}.
Our zero-shot emulator that is initialized with conus404 continues to resolve these orographic winds more sharply than the ERA5 boundary conditions over a 33hr-ahead forecasting window.
Notably, the zero-shot emulator also captures a propagating vertical structure of the cold front in~\cref{fig:casestudy_vertical_calitile_20160501}, and the existence of low-level barrier winds (Sierra barrier jet) from the mountain range diverting winds northward (see~\cref{fig:sierra_barrier_jet}).
The zero-shot emulator fails to capture the correct propagation speed of the front, but finetuning the emulator on $\approx$3 years of California weather improves the propagation speed, front sharpness, and 33hr-ahead orographic winds.
Both the zero- and few-shot emulators underresolve very high-resolution features such as convective cells inside the front.

\begin{figure}[t]
    \centering
    \includegraphics[width=1.\linewidth]{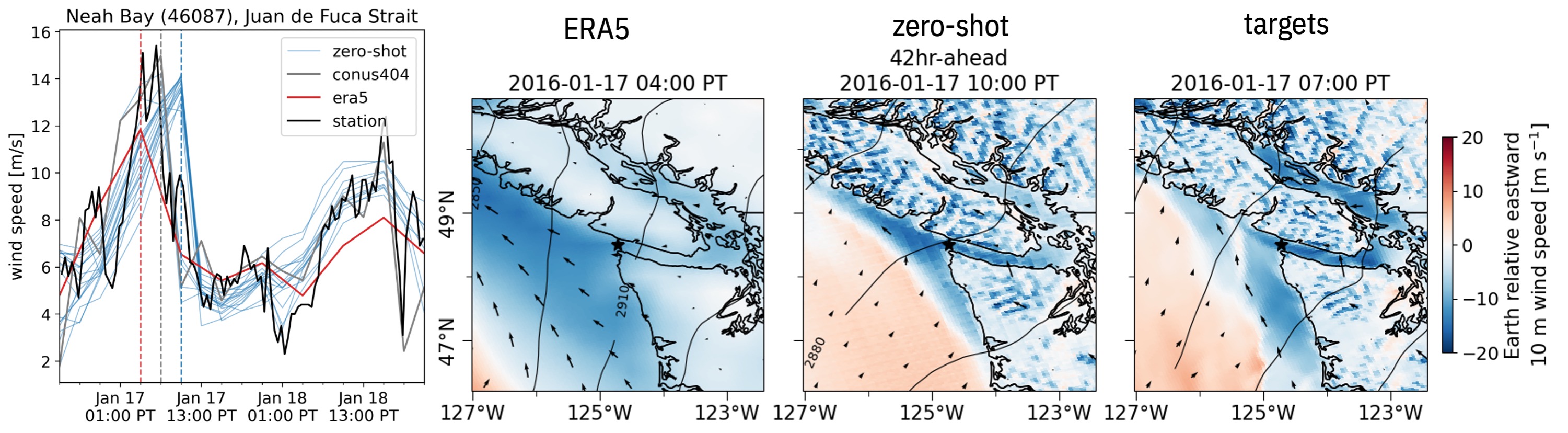}
    \caption{\textbf{Gap winds case study.} A buoy in the western exit of the Strait of Juan de Fuca in the Pacific Northwest (located at the black star in 4th plot) observed strong wind speeds from air that is being channeled along the strait's axis on Jan 17 2016. The 1st plot shows that observations (black) of strong surface wind speeds at this buoy are more accurately matched by the zero-shot emulator's 48hr-ahead forecasts (blue trajectories), and the conus404 targets (gray), in comparison to ERA5 (red). The 2nd-4th plots show the corresponding eastward wind fields for ERA5, the zero-shot 42hr-ahead forecast, and conus404 targets at the timestamp of maximum wind speed; all overlaid with ERA5 geopotential isocontours. Extending this observational analysis to a timeframe from 2016 to 2020 in~\cref{fig:neah_bay_wind_distribution} shows that the zero-shot forecasts have a more accurate distribution of surface wind speeds in comparison to ERA5.}
    \label{fig:casestudy_juan_de_fuca}
\end{figure}

For the second case study, we look at another held-out region (Pacific Northwest) in which gap winds are created by a 20km-narrow valley, called the Strait of Juan de Fuca.~\Cref{fig:casestudy_juan_de_fuca} shows that the zero-shot emulator can simulate the fast ageostrophic winds that are channeled through this valley, which is on the verge of being underresolved in ERA5. A comparison with a weather buoy at the strait's center shows that the zero-shot emulator captures those fast winds more accurately than ERA5 over the depicted timeframe (see~\cref{fig:casestudy_juan_de_fuca}-left). The zero-shot emulator's 24hr-ahead forecasts also capture strong wind speeds (8-10m/s) more accurately than ERA5 in a comparison with the weather buoy over Jan 2016 to Dec 2020 in~\cref{app:juan_de_fuca_obs}.

\section{Discussion}\label{sec:discussion}
The results in~\cref{sec:case_study} show that a km-scale emulator can simulate mesoscale phenomena in regions that were unseen during training. Based on this, we suggest that region-generalization of dynamic atmospheric patterns is possible if ``similar'' patterns occur in the training set, independent of where they occur. In our case, the zero-shot emulator simulates gap-channeled winds (\cref{fig:casestudy_juan_de_fuca,fig:neah_bay_wind_distribution}), frontal system propagation (\cref{fig:casestudy_calitile_20160501,fig:casestudy_vertical_calitile_20160501}), and a barrier jet (\cref{fig:sierra_barrier_jet}). The individual realizations, such as the Sierra barrier jet, are unique to the US West Coast, but other examples of the same mesoscale phenomena occur in the training set (e.g., East-Andean barrier jet). As ML methods are known to extrapolate poorly~\cite{bishop06bishop,sun25grayswangeneralization}, this suggests that the dynamics of the Sierra barrier jet and the other successfully simulated phenomena lie within the manifold of input-output pairs of the Eastern US and South America, despite their differing regional topography.
A more precise definition of what constitutes ``similar'' mesoscale patterns that generalize, however, is still unclear, and future work could lean on data-centric ML and novel distance metrics to refine such understanding~\cite{alvarezmelis20ot}.

The forecasting skill of the few- and zero-shot emulators in~\cref{sec:few-shot,sec:zero_shot} shows that a km-scale emulator can learn internal representations of atmospheric dynamics that generalize across regions and across hemispheres.
While our evaluation focuses on withholding the entire Western US, it does not specify which regions the emulator may be able to generalize to. For example, could the emulator generalize to tropical or polar dynamics if those dynamical regimes are withheld? As such, we see our work as the first proof of concept that successful region-generalization is possible in km-scale emulators.
We encourage follow-up work, such as using km-scale emulators as tools for delineating zones of dynamical similarity across which emulators might generalize -- complementary to climatologically static Köppen-Geiger zones -- or further improving the understanding of internal representations of the atmosphere that ML emulators learn.

By addressing region-generalization, we move closer to a foundation model for km-scale atmospheric dynamics, which we consider to be a hypothetical emulator with the same adaptability as km-scale models such as the data-generating Weather Research and Forecasting (WRF) model~\cite{skamarock19wrfv4}. Similar to WRF, our emulator can be queried over multiple regions, but WRF still provides more adaptability, in particular in the choice of parametrizations and boundary conditions.
WRF parametrizations, such as the choice of boundary layer scheme, are typically tuned specifically for each region~\cite{chinta21wrfparametrizations}. Here, we trained on two WRF datasets and evaluated, on purpose, on a subset of the second dataset such that the parametrization choice is consistent, but ideally a foundation model would adapt parametrizations to observations or allow for control and sensitivity analyses over those parametrizations.
WRF is also used for operational forecasts~\cite{james22hrrreval}, and
generalization to operationally available initial or boundary conditions could be achieved by finetuning our reanalysis-trained emulator on analyses (e.g., HRRRv1 analysis) and forecasts (e.g., NOAA GFS forecasts).
Other extensions towards a foundation model could include relaxing our fixed resolution and tile size, predicting rain~\cite{yuval26precip},
sharpening high-resolution features with probabilistic emulators~\cite{lang26aifscrps,kossaifi26atlas,kurinchi21wisosuper}, or dynamically downscaling climate model data by focusing on long-term rollout stability~\cite{wattmeyer25ace2}.

\label{sec:physics_generalization}

\label{sec:limitations}

We demonstrated that a km-scale emulator can generate skillful forecasts in regions that were never seen during training, and capture mesoscale phenomena such as frontal systems or terrain-induced winds. Moreover, pretraining a km-scale emulator on multiple regions can reduce requirements for region-specific high-resolution data by up to 97\%. Our work opens new pathways towards operational km-scale weather forecasts in data-sparse regions, climate dynamical downscaling, or using emulators as tools for understanding regional atmospheric dynamics.

\label{sec:conclusion}

\subsection*{Data availability}
ERA5 can be downloaded from \url{https://doi.org/10.24381/cds.bd0915c6} with a CC-BY-4.0 license. The conus404 data was downloaded from \url{https://doi.org/10.5065/ZYY0-Y036} and the saag-era5 data from \url{https://doi.org/10.5065/6XQW-ZB02}, both with a CC-BY-4.0 license. HRRR data was downloaded from \url{https://registry.opendata.aws/noaa-hrrr-pds} with a public license using Herbie~\cite{blaylock24herbie}. Weather station data from the NOAA National Data Buoy Center can be downloaded at \url{https://www.ndbc.noaa.gov}. Development relied on NumPy, PyTorch, xarray, Zarr, Claude, VS Code, and WeatherBenchX.

\subsection*{Code availability}
The code will be made publicly accessible and DOI-referenced upon journal publication. %at \url{https://github.com/NASA-IMPACT/prithvi-wxc-v2-mscale} upon publication.

\subsection*{Acknowledgments}
We thank Maren Höver and Milan Klöwer for extensive discussions on the hemisphere flip augmentation. We are grateful to Raffaele Ferrari, Paul O'Gorman, Elizabeth Barnes, Shahine Bouabid, and Noelle Selin for high-level discussions regarding the direction of this work. We appreciate Dale Durran's thoughts on probing for terrain-induced winds. We thank McKenzie Hicks and Courtney Long for project management support, and are also grateful to Anastasia Georgiou, Gabby Nyirjesy, Juan Nathaniel, Levente Klein, Marcus Freitag, Movina Moses, Theodore van Kessel, and Sandeep Chinta.
We gratefully acknowledge the data curators at NSF NCAR, NOAA, USGS, SAAG, ECMWF, and additional organizations, on whose sustained efforts this work critically depended.

This work was supported by NASA’s Office of the Chief Science Data Officer and Earth Science Division’s Earth Science Scientific Computing, Earth Science Data Systems Program, and the Earth Science Modeling and Analysis Program.

\subsection*{Author contributions}
BL conceptualized, conducted, and led the study. PG and CW contributed to the design and analysis of atmospheric science components. JJ and JS contributed to model architecture discussions and code. IK and SR contributed to dataloader discussions. CW, SR, JB-M, RR, and JS contributed to funding acquisition, administration, and high-level feedback. All authors contributed to writing and editing.

\subsection*{Competing interests}
The authors declare no competing interests.

\bibliographystyle{splncs04}
\bibliography{references}

\appendix
\renewcommand{\theHsection}{app.\thesection}
\counterwithin*{figure}{section}
\counterwithin*{table}{section}
\renewcommand{\thefigure}{\Alph{section}\arabic{figure}}
\renewcommand{\thetable}{\Alph{section}\arabic{table}}
\renewcommand{\theHfigure}{app.\thefigure}
\renewcommand{\theHtable}{app.\thetable}

\section{Methods}\label{sec:data}

\subsection{Problem statement}\label{sec:problem_statement}

We seek for an emulator, $f$, with parameters, $\theta$, that learns the mapping

\begin{equation}
f_\theta(x_{t-\Delta t}^k, x_{t}^k, x_F^k, \overline{x}_{t+\Delta t_{BC_1}}^k, \overline{x}_{t + \Delta t_{BC_2}}^k, \Delta \mathbf{t}_{BC}) = \hat{x}_{t+\Delta t}^k,
\end{equation}
where we represent the state of the atmosphere above a region of interest, $k$, at time, $t$, as a tensor $x_t^k\in \mathds{R}^{C,H,W}$, and the region's number of pixels in the north-south direction as $H$ and in the east-west direction as $W$. The state contains $C=C_{\text{surf}} + L C_{\text{vert}}$ channels with $C_{\text{surf}}$ surface prognostic variables, $L$ vertical levels, and $C_{\text{vert}}$ vertically-resolved prognostic variables.
We assume that the future state over this region, $x_{t+\Delta t}^k$, is influenced by a two-timestep history of the region, $[x_{t-\Delta t}^k,x_t^k]$, the static forcings, $x_\text{F}^k\in\mathds{R}^{C_F,H,W}$, with $C_F$ static forcing variables, and boundary conditions (BCs), $\overline{x}^k_t\in\mathds{R}^{C_{BC},H_{BC},W_{BC}}$, for two temporal offsets, $\Delta \mathbf{t}_{BC} = [\Delta t_{BC_1}, \Delta t_{BC_2}]$, i.e., $[\overline{x}_{t + \Delta t_{BC_1}}^k, \overline{x}_{t + \Delta t_{BC_2}}^k]$.
The BCs are vertically-resolved, such that $C_{BC}={C_{BC,\text{surf}}} + L_{BC}C_{BC,\text{vert}}$, and spatial ($H_{BC},W_{BC}$) and vertical ($L_{BC}$) discretization may differ from the prognostic state. Absolute position and time are not part of the inputs (see~\cref{app:extended_ablations}).

We define region-generalization as a domain adaptation problem~\cite{pan10domainadaptation} of finding parameters that minimize the expected loss, $\epsilon$, in a target region
\begin{equation}
\epsilon_T(\theta) = \mathds{E}_{(t,k) \sim (\mathcal{T}_T,\mathcal{K}_T)}\left[\mathcal{L}\big(f_\theta(\mathbf{x}_t^k), x_{t+\Delta t}^k\big)\right],
\end{equation}
where $\mathbf{x}_t^k = [x_{t-\Delta t}^k, x_t^k, x_F^k, \overline{x}_{t+\Delta t_{BC_1}}^k, \overline{x}_{t+\Delta t_{BC_2}}^k, \Delta \mathbf{t}_{BC}]$ are the emulator inputs, $x_{t+\Delta t}^k$ are the emulator targets, and $\mathcal{L}$ is the loss function. The superscript $k$ indexes the position of the regional tiles within the sets of possible positions, $\mathcal{K}_T$ and $\mathcal{K}_S$, in the target ($_T$) and source ($_S$) regions, and $t$ indexes time in the sets $\mathcal{T}_S$ and $\mathcal{T}_T$. We consider the zero-shot setting in which the optimal parameters are determined on the source region, i.e., $\theta_S = \text{argmin}_\theta \epsilon_S(\theta)$, and the few-shot setting where $f_{\theta_S}$ is finetuned on a temporal subset in the target region.

\subsection{Dataset choices}\label{sec:dataset_choices}
\label{sec:bcs}

\subsubsection{Prognostic state.}~\cref{tab:input_output_vars} details the emulator inputs and outputs. We choose the prognostic variables to match the governing equations in WRFv4~\cite{skamarock19wrfv4}, excluding vertical velocity, as detailed in~\cref{sec:architecture_ablations}. We convert both saag-era5 and conus404 from their distributed variables into the prognostic variables, e.g., we convert absolute temperature into perturbation potential temperature. As such, the prognostic inputs ($[x_{t-\Delta t}^k, x_t^k]$) are 3hr ($\Delta t$) snapshots from WRF model simulations of 5 ($C_{\text{vert}}$) vertical variables (t, u, v, z, q) at $12$ ($L$) levels and 6 ($C_{\text{surf}}$) prognostic surface variables (t2, u10, v10, psfc, tsk, q2).

\subsubsection{Boundary and static forcings.} To inform the emulator about regional characteristics, we choose two ($C_F$) relevant static surface variables (elevation, land use) from the list of WRF static variables~\cite{skamarock19wrfv4}. We also include lower-resolution fields from a global model, in particular two ($T_{BC}$) consecutive 6hr snapshots from ERA5 of 5 ($C_{BC,\text{vert}}$) vertically-resolved variables (t, u, v, z, q) at 13 ($L_{BC}$) levels and 4 ($C_{BC,\text{surf}}$) surface variables (t2, u10, v10, psfc) at $[t{-}3\text{hr},t{+}3\text{hr}]$ or $[t,t{+}6\text{hr}]$. We choose 6hr instead of 3hr snapshots because Sha et al.~\cite{sha26ncarlam} reports that this temporal offset improves long-term dynamics and because 6hr data would be available for climate dynamical downscaling extensions. The temporal offsets are used as scalar inputs, i.e., $\Delta \mathbf{t}_{BC} = [-3,3]$ or $[0,6]$. The 25km ERA5 data is bilinearly reprojected onto the 4km WRF horizontal grid. Both saag-era5 and conus404 were originally generated by updating the lateral boundary of the entire domain every 3 hours with ERA5 data~\cite{dominguez24saagera5,rasmussen23conus404}, and conus404 additionally applied spectral nudging, i.e., overwrote the prognostic state above the boundary layer with a low-wavenumber spectral interpolation between itself and ERA5 every 2min~\cite{rasmussen23conus404}.

\subsubsection{Vertical grid.} We represent prognostic variables on a terrain-following vertical grid, as this grid choice has been reported to help represent near-surface winds, extreme events, and precipitation~\cite{sha25terrainfollowing}. The conus404 dataset has 51 sigma-p levels with a 50hPa model top, and saag-era5 has 61 sigma-p levels with a 10hPa model top. To harmonize these two vertical grids, we choose a subset of vertical levels for which the base pressure levels over the sea approximately correspond to $[1000, 975, 950, 925, 900, 850, 800, 700, 500, 300, 200, 100]$hPa. We choose to represent the boundary forcings on pressure coordinates to facilitate extensions to driving the km-scale emulator with GFS, AIFS, or other global forecasts~\cite{moldovan26aifs}. For this, we choose the same 13 pressure levels as GraphCast and WeatherBench2, i.e., $[1000, 925, 850, $$700, 600, 500, $$400, 300, 250, $$200, 150, 100, 50]$ hPa~\cite{lam23graphcast}.

\begin{table}[t]
\centering
\caption{Input and output variables for Prithvi-WxCv2. The $l$ and ${l^\prime}$ subscripts refer to the index into the vertical layers of the prognostic variables and the boundary conditions, respectively.}
\label{tab:input_output_vars}
\begin{tabular}{llll}
\toprule
\multicolumn{4}{c}{\textbf{Prognostic (input and output)}} \\
\midrule
Symbol & Description & Units & Time \\
\midrule
$T_l$ & Perturbation potential temperature & K & Snapshot \\
$U_l$ & Wind speed in model-grid eastward direction & m/s & Snapshot \\
$V_l$ & Wind speed in model-grid northward direction & m/s & Snapshot \\
$Z_l$ & Perturbation geopotential & m$^2$/s$^2$ & Snapshot \\
$Q_l$ & Water vapor mixing ratio & kg/kg & Snapshot \\
$T_{2m}$ & 2-meter air temperature & K & Snapshot \\
$u_{10m}$ & 10-meter wind speed in eastward direction & m/s & Snapshot \\
$v_{10m}$ & 10-meter wind speed in northward direction & m/s & Snapshot \\
$q_{2m}$ & 2-meter specific humidity & kg/kg & Snapshot \\
$T_s$ & Surface skin temperature & K & Snapshot \\
$p_s$ & Atmospheric pressure at surface & Pa & Snapshot \\
\midrule
\multicolumn{4}{c}{\textbf{Boundary conditions (input only)}} \\
\midrule
Symbol & Description & Units & Time \\
\midrule
$\overline{T}_{l^\prime}$ & ERA5 air temperature & K & Snapshot \\
$\overline{U}_{l^\prime}$ & ERA5 wind speed in eastward direction & m/s & Snapshot \\
$\overline{V}_{l^\prime}$ & ERA5 wind speed in northward direction & m/s & Snapshot \\
$\overline{Z}_{l^\prime}$ & ERA5 geopotential & m$^2$/s$^2$ & Snapshot \\
$\overline{Q}_{l^\prime}$ & ERA5 specific humidity & kg/kg & Snapshot \\
$\overline{T}_{2m}$ & ERA5 2-meter air temperature & K & Snapshot \\
$\overline{u}_{10m}$ & ERA5 10-meter wind speed in eastward direction & m/s & Snapshot \\
$\overline{v}_{10m}$ & ERA5 10-meter wind speed in northward direction & m/s & Snapshot \\
$\overline{p}_s$ & ERA5 atmospheric pressure at surface & Pa & Snapshot \\
\midrule
\multicolumn{4}{c}{\textbf{Static forcings (input only)}} \\
\midrule
Symbol & Description & Units & Time \\
\midrule
$z_s$ & Surface height of topography & m & Invariant \\
$L_s$ & Land use index & cat. & Invariant \\
\midrule
\multicolumn{4}{c}{\textbf{Auxiliary information (input only)}} \\
\midrule
Symbol & Description & Units & Time \\
\midrule
$\Delta \mathbf{t}_{BC}$ & Temporal offsets of boundary conditions & hr & - \\
\bottomrule
\end{tabular}
\end{table}

\subsection{Model architecture and trainer}\label{sec:architecture}

\subsubsection{Encoder.} 
\begin{figure}[t]
    \centering
    \includegraphics[width=1.\linewidth]{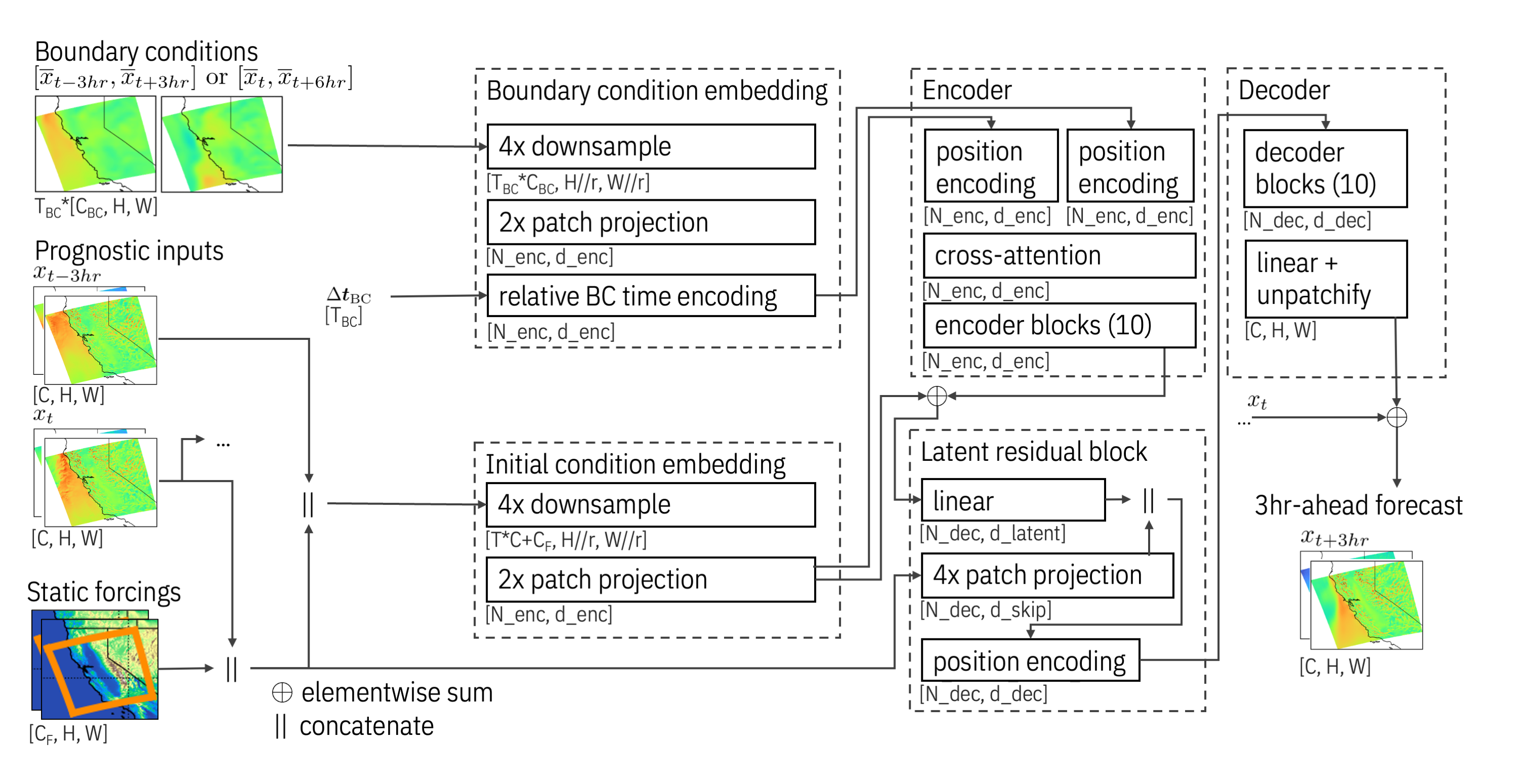}
    \caption{\textbf{Model architecture.}
Our emulator maps the prognostic inputs, boundary conditions (BCs), and static forcings over a region of interest to a 3hr-ahead forecast, totaling 272 input ($T_{BC}C_{BC}+TC+C_F$) and 66 output channels ($C$) over $H{=}W{=}192px{\approx}800km$ tiles. The architecture does not use global position encodings, such that regional characteristics must be inferred from these inputs alone.
    The encoder operates at 4$\times$ downsampled spatial resolution and incorporates ERA5 BCs via cross-attention. The temporal mismatch between the prognostic state 3hr-steps and ERA5 6hr-steps is resolved by adding an embedding of the temporal offsets. The latent residual block has a skip connection to the input, $x_t$, such that the decoder block operates at full-resolution.}
    \label{fig:model_architecture}
\end{figure}

We depict the encoder-decoder architecture of our emulator in~\cref{fig:model_architecture} and designed it by extending a vanilla vision transformer (ViT)~\cite{dosovitskiy21vit} with architectural elements from~\cite{kossaifi26atlas,dosovitskiy21vit,bodnar25aurora,sha26ncarlam,lang26aifscrps,peebles23dit}.
We chose a transformer for architectural flexibility~\cite{schmude24prithviwxc}, but graph~\cite{lam23graphcast,cachay20graphino} or operator-based~\cite{lutjens22mno} architectures would have also been reasonable.
The first stage in our encoder is a 4$\times$ ($r$) bilinear downsampling of all inputs, including the 4km-reprojected boundary conditions, intuitively encouraging the encoder to learn large-scale patterns~\cite{kossaifi26atlas}. The downsampled prognostic inputs and BCs are independently divided into patches of size $p_\text{enc}=2$, linearly projected into the encoder embedding dimension $d_\text{enc}=1024$, and summed with a Fourier position encoding. We use cross-attention with the prognostic inputs as query and BCs as key and value to mix both input streams. We choose cross-attention instead of addition~\cite{sha26ncarlam} or concatenation~\cite{abdi26hrrrcast} because cross-attention can correlate differing numbers of tokens, thus giving the flexibility to use lower-resolution BC embeddings or avoid regridding the BCs. The encoder comprises 10 blocks, each applying an adaptive layernorm, self-attention with 16 heads, a residual connection, a second adaptive layernorm, an MLP of dimension 4096, and a second residual connection. We use adaLN-zero~\cite{peebles23dit} to initialize each block's transformation as identity and, thus, bias the emulator towards the simplest forecast baseline (persistence)~\cite{lutjens25internalvariability} -- and observe a significant improvement (see~\cref{sec:architecture_ablations}). For adaLN-zero, we initialize all adaptive layernorms to apply no scale or shift and introduce a gating projection that scales the self-attention and MLP contributions to zero in each residual connection, i.e., we use ($x {\leftarrow} x + g \cdot \mathrm{Attn}(x)$) instead of ($x {\leftarrow} x + \mathrm{Attn}(x)$). We incorporate the BC time difference, $\Delta \mathbf{t}_\text{BC}$, via modulation, i.e., a linear projection that is multiplied with the boundary condition patches.

\subsubsection{Decoder.} As the first step of the decoder, we merge the encoded state with a skip connection to the prognostic inputs at timestep $t$ and static surface variables.
The merging is done by projecting and unpatchifying the encoded state into a 4x downsampled horizontal dimension (48$\times$48) and a number of latent encoder channels, chosen as 384 ($d_\text{latent}$). The skip-connected inputs are patchified with a patch size that matches the downsampling (i.e., $r=4$) and projected into a number of hidden skip channels, chosen as 640 ($d_\text{skip}$). Both are then concatenated in the channel dimension (i.e., the token dimension, $d_\text{latent}$), flattened, and summed with a Fourier position encoding. The decoder then uses 10 blocks that are the same as in the encoder. The output is linearly projected into the output channel dimension and unpatchified. Finally, we add the output onto a skip connection from the prognostic inputs at time $t$, similar to~\cite{schmude24prithviwxc}, such that the encoder-decoder learns a residual. The complete architecture has 386M parameters.

\subsubsection{Trainer.} While probabilistic emulators are known to overcome blurring artifacts~\cite{lang26aifscrps}, we train a deterministic emulator with a pixelwise MSE loss to focus our evaluation on region-generalization. Our loss function equally weights all pixels due to the WRF equal-area grid and all channels for simplicity -- albeit tuning surface loss weights could improve skill~\cite{moldovan26aifs}. We normalize the inputs and targets via z-score normalization with scalers that are computed per channel, per dataset, and averaged across all timestamps and pixels in the training set. We choose the AdamW optimizer~\cite{loshchilov18adamw} with a weight decay of 0.00001. We use the same initial learning rate of 0.00005 during multi-region pretraining, training the region-specific emulator, and region finetuning. For multi-region pretraining and region-specific training, we use a linear warmup with factor 10 over 5 epochs. For region finetuning, we reset the optimizer state and use no warmup. The optimal learning rate, weight decay, and warmup schedule were determined by training a 3-year region-specific emulator on California.

\subsubsection{Evaluation.} Among others, we evaluate the emulators on 3hr-ahead forecasting skill, which we define as the normalized mean square error (NMSE):

\begin{equation}
\label{eq:skill}
\epsilon_{T,k}(\theta) = \frac{1}{|\mathcal{T}_T|CHW} \sum^{|\mathcal{T}_T|} \sum^C_{c=1} \frac{1}{\sigma_c^2}\sum^H_{h=1} \sum^W_{w=1} \left(f_\theta({\mathbf{x}}_{t}^k)_{c, h, w} - x_{t+\Delta t, c, h, w}^k\right)^2,
\end{equation}

where $k$ indexes a chosen target region, $|\mathcal{T}_T|$ is the number of time steps in a validation or test set, and $\sigma_c$ is the channel-wise standard deviation across time and space of the training set.

\subsection{Hemisphere flip augmentation}\label{app:hemisphere_flip_augmentation}

\begin{figure}[t]
    \centering
    \includegraphics[width=1.\linewidth]{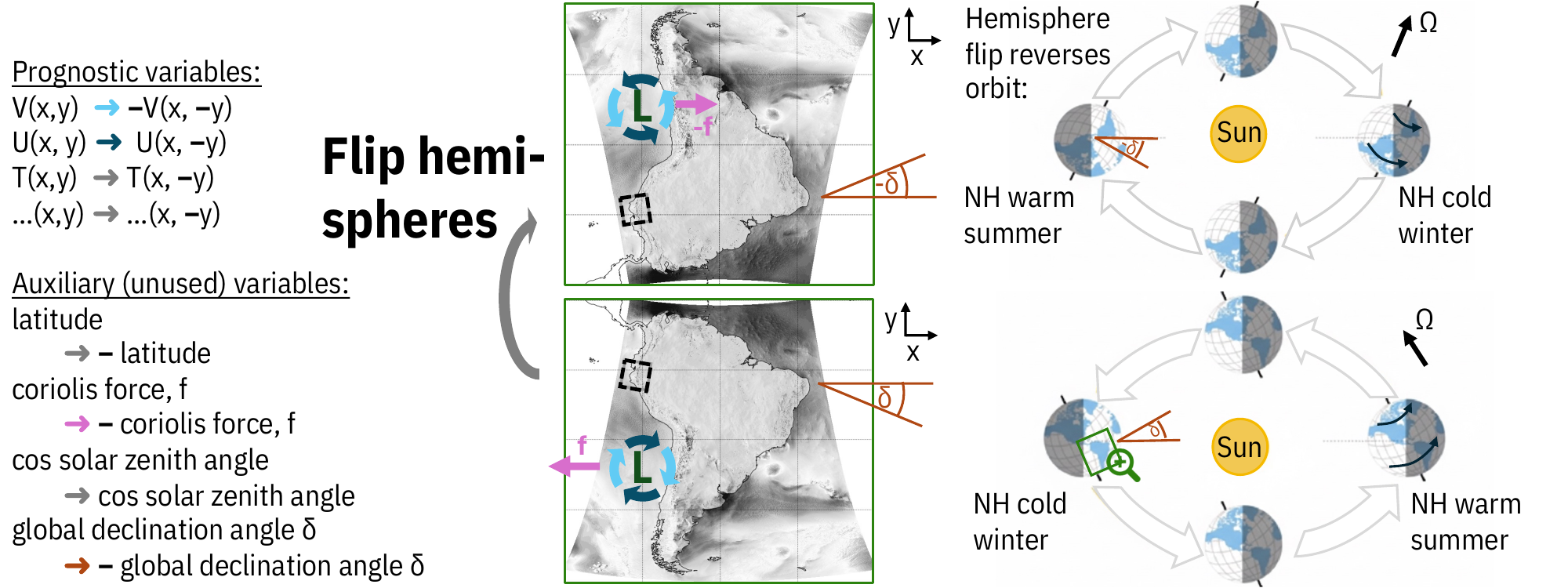}
    \caption{\textbf{Hemisphere flip augmentation.} To improve region-generalization across hemispheres, we randomly flip a sampled tile (black dashed rectangle) into the opposite hemisphere. The augmentation includes inverting the sign of northward winds, V, Coriolis force, f, the solar declination angle, $\delta$, and latitude.} \label{fig:hemisphere_flip_augmentation}
\end{figure}

We propose a hemisphere flip augmentation, called HemFlip, that is illustrated in~\Cref{fig:hemisphere_flip_augmentation}. The augmentation is inspired by the need to generalize across hemispheres, where low-pressure systems spin in different directions, and Höver et al.~\cite{hover26spatialoverfit}, who illustrate that global ML emulators fail to simulate Earth's atmosphere if its hemispheres are flipped. Moreover, our training domain is biased with four times more data in the Southern than in the Northern hemisphere, due to the comparative size of the domains.

We apply the augmentation in-memory after sampling a tile, flipping all variables along the north-south pixel coordinate. Then, we invert the sign of northward wind speeds to complete the inversion of clockwise into counter-clockwise low-pressure systems. We would also invert the sign of the latitude, coriolis force, and solar declination angle, as illustrated in~\cref{fig:hemisphere_flip_augmentation}, but we do not use them in our inputs.

In two ablations, the hemisphere flip augmentation notably improves region-generalization into the Northern and Southern hemisphere, indicating that our emulator can learn atmospheric patterns that generalize from either hemisphere into the other.
In detail for the first ablation, we train the adaLN-zero emulator with just one month of data (2016-01) from South America and the US, using the Western US-holdout split in~\cref{fig:multi_region_pretrain}, and evaluate on the California tile and the Guayaquil, Ecuador tile over the same time (2016-01). We ablate this emulator against the same configuration but without augmentation. Training with such little data, the hemisphere flip augmentation improves the validation loss in California (+11\%) and in Ecuador (+9\%).

For the second ablation, we train two emulators with the final architecture over a three-year dataset (2016-01 to 2018-12 over Eastern US and South America) and activate the hemisphere flip augmentation with 25\% probability in one of them. The emulator with hemisphere flip augmentation achieves 10\% better validation loss in California in 2016-01. In particular, the augmentation improves validation RMSE of vertically-resolved east- and northward winds across all levels and prevents upper-level winds (U-29, V-35, V-43) from overfitting to the larger South America training domain. Most other variables are unaffected. In Guayaquil, the augmentation marginally worsens vertically-resolved specific humidity (-1\%), but continues to improve the upper-levels winds ($\approx$+5\% on V-30, V-40, U-30, U-40).

%\clearpage

\section{Extended results}\label{app:extended_results}

\subsection{Region-specific data requirements in a second evaluation domain}\label{app:data_requirement_juan_de_fuca}
\begin{figure}[t]
    \centering
    \includegraphics[width=0.42\linewidth]{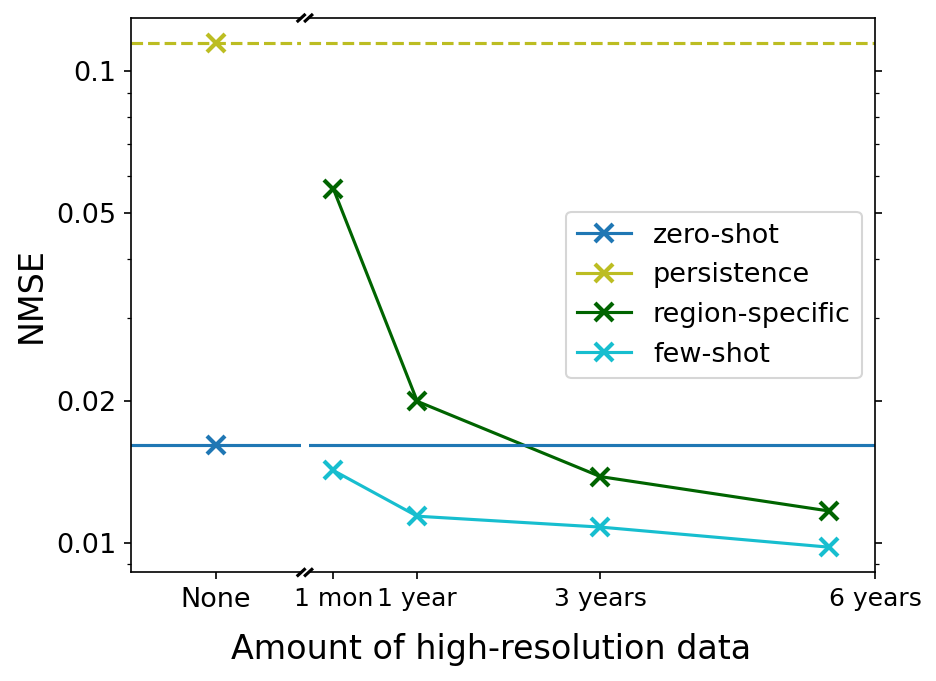}
    \caption{\textbf{Region-specific data requirements in the Pacific Northwest.} The plot shows the 3hr-ahead forecasting skill as a function of the amount of region-specific data that is used for finetuning, analogous to~\cref{fig:data_requirement} but over the Pacific Northwest instead of California.}
    \label{fig:data_requirement_juan_de_fuca}
\end{figure}

We repeated the experiment for region-specific data requirements over a second evaluation domain in the Western US, with results in~\cref{fig:data_requirement_juan_de_fuca}. For this experiment, we evaluate over the Pacific Northwest (upper orange domain in~\cref{fig:multi_region_pretrain}) over all 3hr temporal snapshots from Jan 1st 2021 to Dec 31st 2021. The zero-shot emulator is the same as we used for the evaluation over California, i.e., it was trained over 2016-01 to 2018-12 while withholding the Western US. The region-specific and few-shot emulators are trained over 1 month (2019-11), 1 year (2019-09 to 2020-08), 3 years (2017-09 to 2020-08), and 5.5 years (2015-03 to 2020-08). We withhold four months between the training and evaluation period (2020-09 to 2020-12). The Pacific Northwest domain was never used during hyperparameter optimization of any emulator. Moreover, we use 2015-01 as the time period for early stopping of all emulators to ensure there is no temporal data leakage.

\Cref{fig:data_requirement_juan_de_fuca} includes up to 5.5 years of finetuning data for which the few-shot emulator still outperforms the region-specific emulator in terms of 3hr-ahead forecasting skill. The zero-shot forecast improves over a persistence forecast by over 80\%. With the evaluation period over an entire year (instead of one month in~\cref{fig:data_requirement}), the figure shows that 1 month of finetuning data is sufficient to improve over a region-specific emulator that was trained on 1 year of data, reducing data requirements by up to 91\%.

\subsection{Cold front vertical structure}\label{app:vertical_structure}
\begin{figure}[t]
    \centering
    \includegraphics[width=0.9\linewidth]{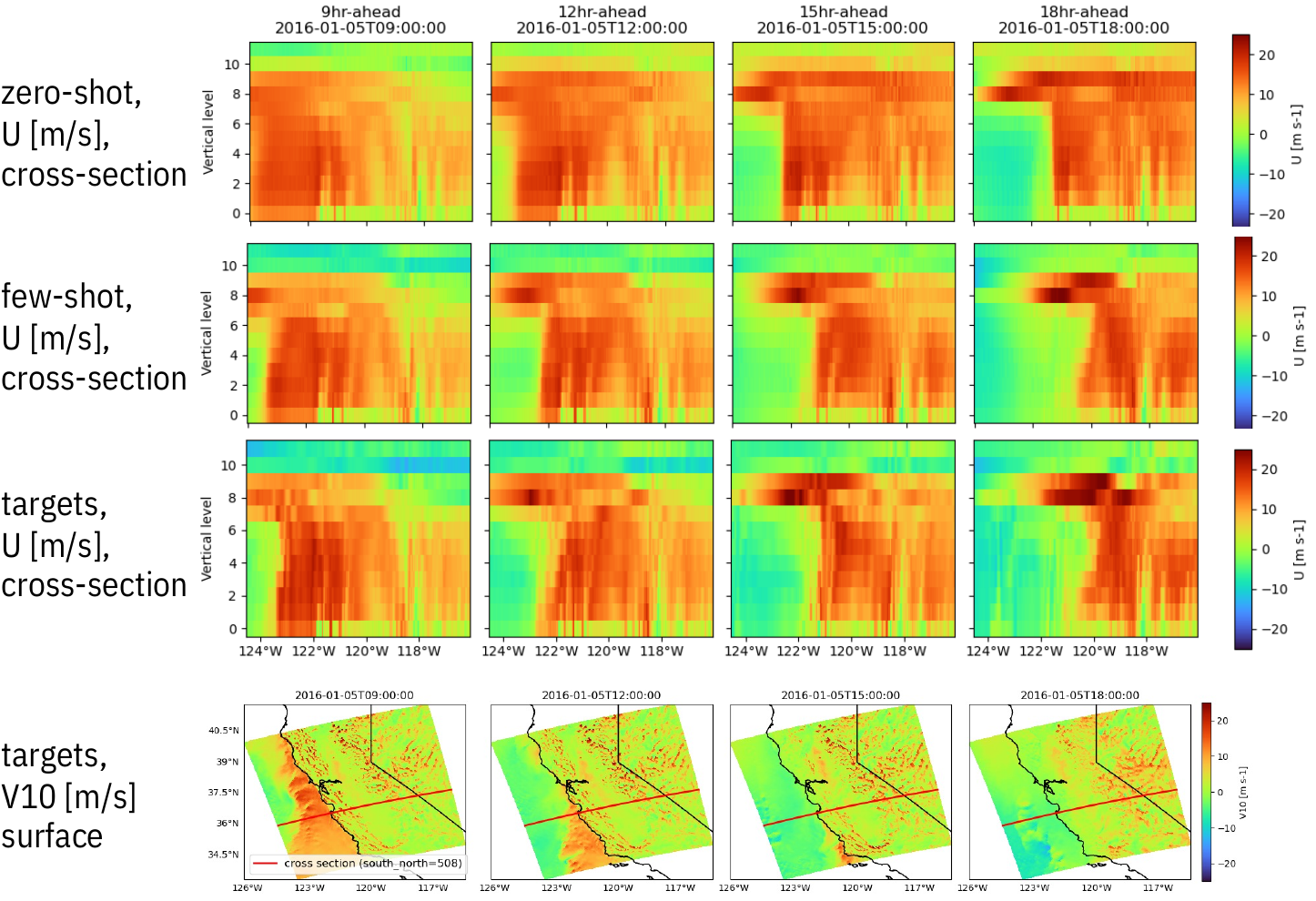}
    \caption{\textbf{Vertical structure in the case study.} The top three plots visualize the eastward wind speeds in m s$^{-1}$ as a vertical cross-section for the zero-shot emulator, few-shot emulator, and conus404 reanalysis, respectively. The y-axes illustrate the vertical level indices with 0 and 11 corresponding to base pressure levels 1000 and 100hPa, respectively. The bottom plot shows the same conus404 northward surface wind speeds as in~\cref{fig:casestudy_calitile_20160501} with a red line that indicates the position of the vertical cross-section.}
    \label{fig:casestudy_vertical_calitile_20160501}
\end{figure}

\Cref{fig:casestudy_vertical_calitile_20160501} illustrates the vertical structure of the frontal system that was discussed in~\cref{fig:casestudy_calitile_20160501}. The eastward wind speeds in the conus404 reanalysis dataset (3rd row) indicate a cold front moving from west to east. In the first timestamp, for example, the cold front is visible as a sharp blue-to-red transition at west-east index 25 and bottom-top indices 0 to 6. The vertical structure of the 9hr to 18hr-ahead forecasts of the zero-shot emulator (top row) also indicates a cold front, although it is moving too slowly, similar to the surface speeds in~\cref{fig:casestudy_calitile_20160501}. The few-shot emulator (2nd row) propagates the cold front with a more accurate speed.

\subsection{Terrain-induced ageostrophic jet}\label{app:sierra_barrier_jet}
\begin{figure}[t]
    \centering
    \includegraphics[width=1.\linewidth]{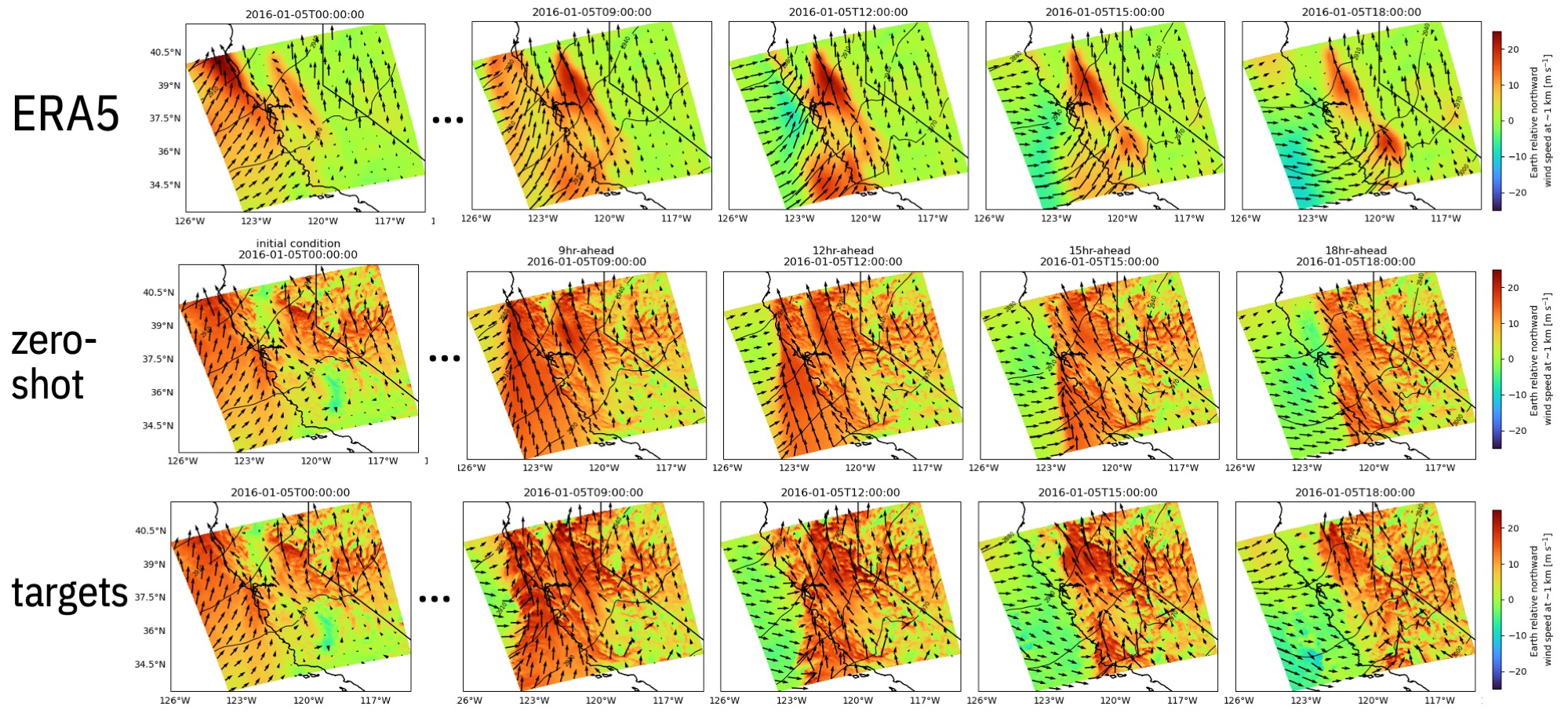}
    \caption{\textbf{Terrain-induced Sierra barrier jet.} The plots show Earth-relative northward wind speed, which is almost parallel to the Sierra Nevada mountain range, at around 1km height (color) with 700hPa ERA5 geopotential-height contours and wind vectors, over California starting on Jan 4, 2016, at 5pm local time. Rows show the ERA5 boundary conditions at 925hPa (top), the zero-shot emulator forecast (middle), and the conus404 reanalysis targets, the latter two at sigma-pressure level 3. The northward wind jet (red) does not follow the geopotential contours and is diverted northward along the windward side of the Sierra Nevada in all plots.}
    \label{fig:sierra_barrier_jet}
\end{figure}

As the cold front approaches the Sierra Nevada from the west, its cold and dense low-level air is too stably stratified to ascend the $\approx$3--4km barrier. The air dams against the windward slope, and the resulting cross-barrier pressure gradient turns the flow into a terrain-parallel, ageostrophic low-level jet~\cite{martin16sierrabarrierjet}. This Sierra barrier jet is a robust mesoscale response to the interaction of synoptic forcing with topography and is strongest around 1km above ground~\cite{neiman13sierrabarrierjet}. \Cref{fig:sierra_barrier_jet} shows that the zero-shot emulator reproduces the southerly jet along the Central Valley in Jan 2016 and its intensification as the front arrives, despite never having been trained over the Western US. The emulator thus either learned to infer the terrain-induced dynamics from the ERA5 boundary conditions or learned to generate them as emergent dynamics.

\subsection{Strait of Juan de Fuca gap winds}\label{app:juan_de_fuca_obs}
\begin{figure}[t]
    \centering
    \includegraphics[width=0.45\linewidth]{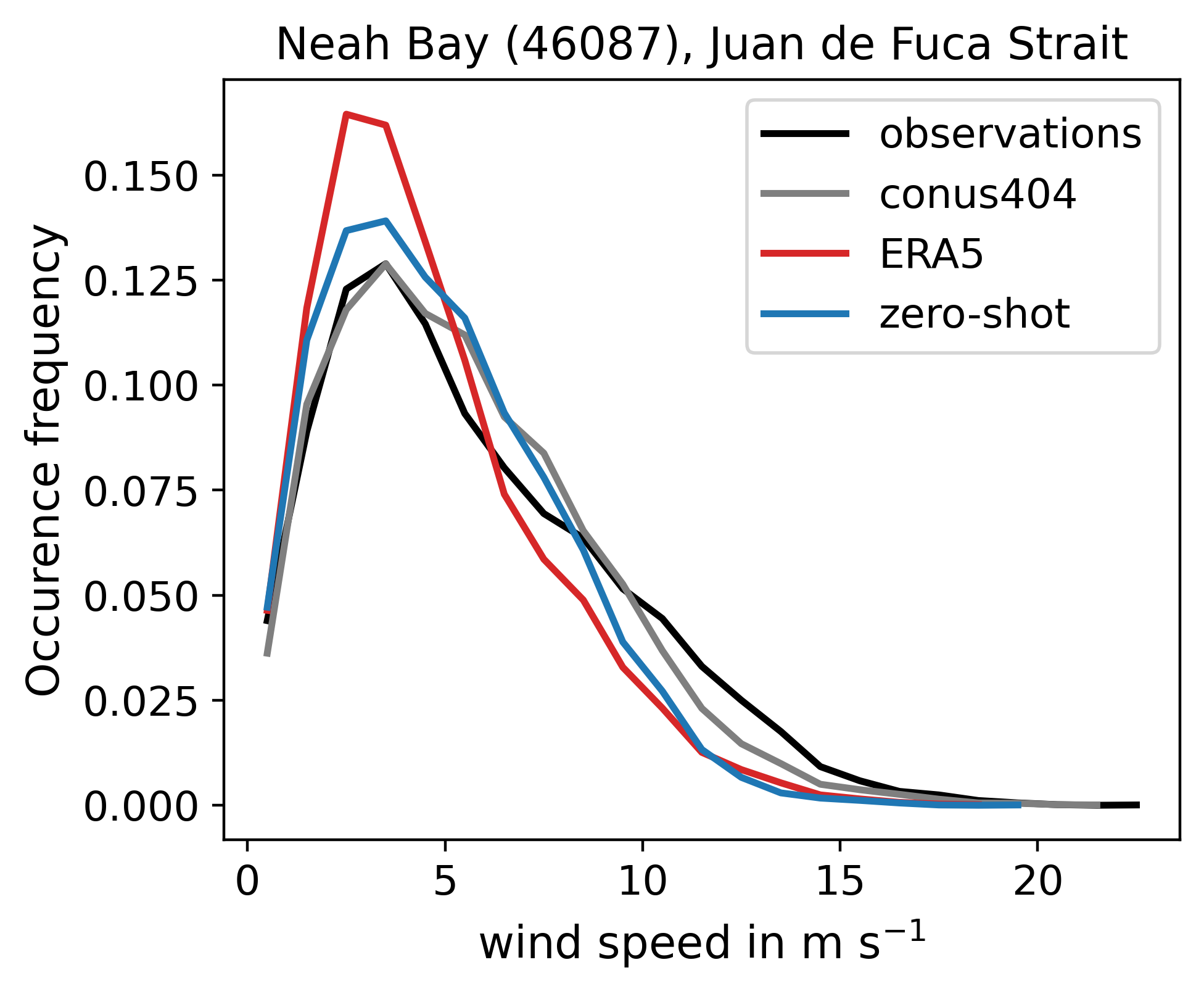}
    \caption{\textbf{Wind speed distribution in the Strait of Juan de Fuca.} We plot the distribution of surface wind speeds at the Neah Bay weather buoy (black) over Jan 2016 to Dec 2020 in comparison to the 24hr-ahead zero-shot emulator (blue), ERA5 (red), and conus404 data (gray).}
    \label{fig:neah_bay_wind_distribution}
\end{figure}

\Cref{fig:neah_bay_wind_distribution} shows the distribution of wind speeds in 24hr-ahead zero-shot forecasts in comparison to station observations at the western exit of the Strait of Juan de Fuca. We plot Neah Bay weather buoy observations of 3.8m wind speed that we raised to 10m height following the power-law recommendation~\cite{liu79powerlaw} by the maintainers NOAA National Data Buoy Center with coefficients from~\cite{hsu94powerlawcoef}, i.e., $\text{wspd}_\text{10m} = \text{wspd}_\text{3.8m} (10/3.8)^{0.11}$. For the conus404, ERA5, and the zero-shot emulator, we plot 10m wind speed, i.e., $\sqrt{u_{10}^2+v_{10}^2}$. To compute the distribution over Jan 1st 2016 to Dec 31st 2020, we aggregate all 3hr snapshots for the zero-shot and conus404 data, all 6hr snapshots from ERA5, and subselect observations to 3-hourly.

\Cref{fig:neah_bay_wind_distribution} shows that the 24hr-ahead zero-shot forecasts (blue) correct the distribution of the ERA5 boundary forcings closer to observed wind speeds in the Strait of Juan de Fuca. The ERA5 reanalysis (red) overestimates the frequency of weak (1-5 m/s) winds and underestimates the frequency of strong (8-10 m/s) and extreme winds (>10 m/s) in comparison to observations, following the expectation that the $\sim$25km resolution underresolves the 20km-wide strait. The conus404 reanalysis shows weak and strong winds that more accurately follow observations, but does not track observations perfectly. The zero-shot emulator's 24hr-ahead forecasts of extreme winds are comparable to ERA5, and they could presumably be improved by using a probabilistic emulator. But, crucially the 24hr-ahead zero-shot forecasts -- which used conus404 as targets in the Eastern US -- predict a distribution of weak and strong winds that more accurately follows observations than ERA5. The correction of strong winds gives further evidence that the zero-shot emulator learned an internal representation of atmospheric dynamics that can simulate the gap-channeling effect of the Strait of Juan de Fuca.

\subsection{Architecture ablations and patch artifacts}\label{sec:architecture_ablations}

In designing our architecture, we started with a vanilla ViT and found that there is no silver bullet; rather, each architectural choice improves the emulator little by little. One of the most challenging issues for us is patch artifacts, which are visible as unphysical discontinuities at the boundary of every patch, e.g., every 8 pixels in the vanilla ViT predictions of 3hr-ahead surface temperature in~\cref{fig:architecture_ablations_t2}. To resolve patch artifacts and improve overall accuracy, we conduct the following ablations. We conduct most ablations with a region-specific setup and then use the best-performing architecture for multi-region pretraining. For the region-specific setup, we train a ViT on 2016-02 to 2018-12 over only the California tile, and evaluate on 2016-01. We terminate training when the validation loss, i.e., the 3hr-ahead forecasting skill from~\cref{eq:skill} over California in 2016-01, plateaus. Using the final checkpoint, we report the impact of our architectural ablations on the validation loss and patch artifacts:

\begin{figure}[t]
    \centering
    \renewcommand{\thesubfigure}{\arabic{subfigure}}
    \begin{subfigure}{\linewidth}
        \centering
        \includegraphics[width=1.\linewidth]{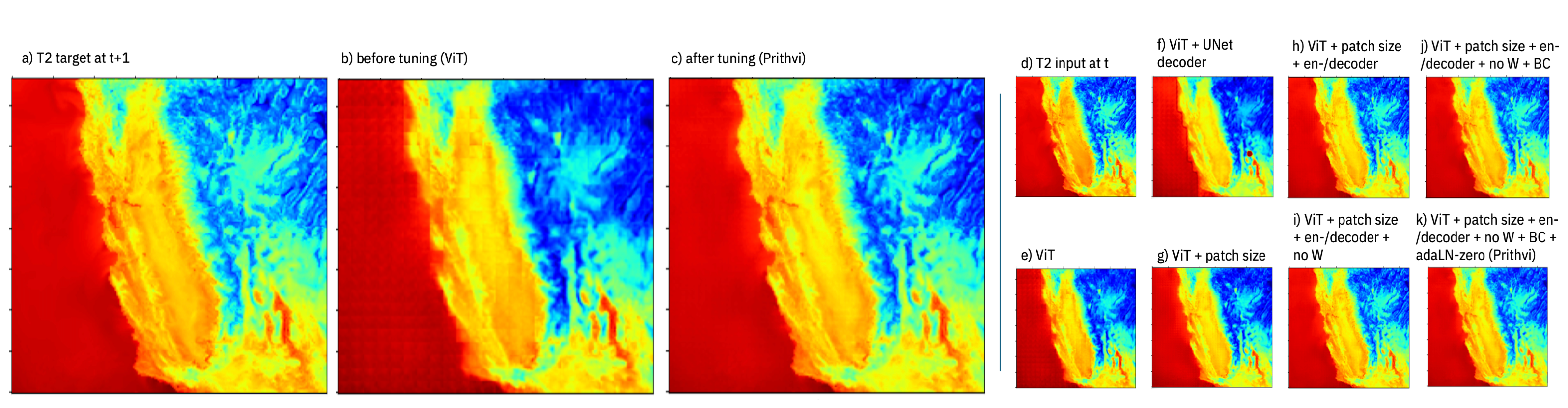}
        \caption{2m near-surface temperature (T2)}
        \label{fig:architecture_ablations_t2}
    \end{subfigure}
    \vspace{1em}
    \begin{subfigure}{\linewidth}
        \centering
        \includegraphics[width=1.\linewidth]{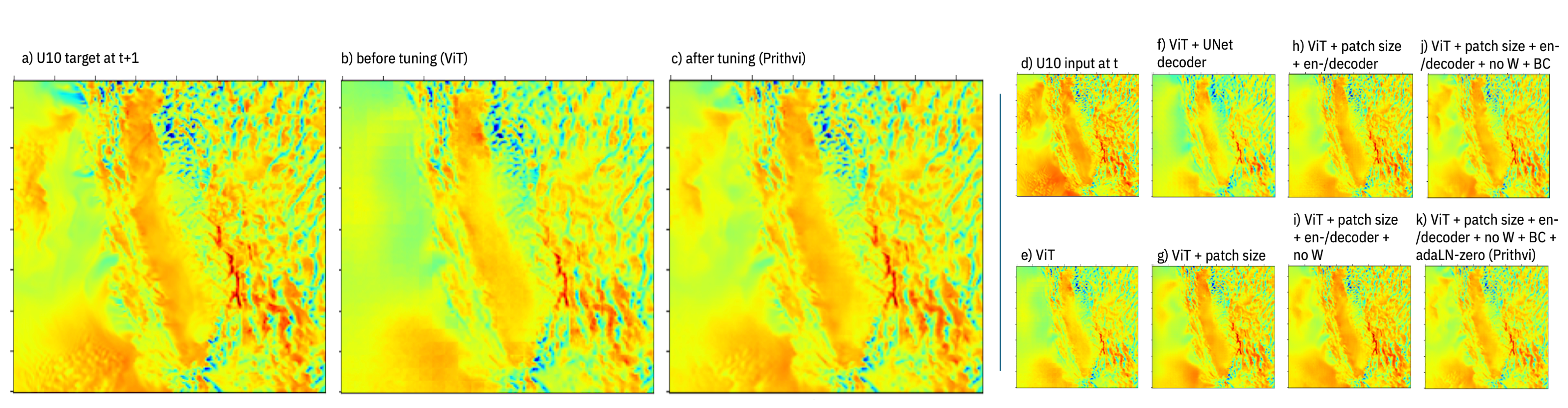}
        \caption{10m eastward surface winds (U10)}
        \label{fig:architecture_ablations_u10}
    \end{subfigure}
    \caption{\textbf{Architecture ablations.} Each subfigure shows the target field (a), the associated prediction before architecture optimization (b), and the prediction after architecture optimization (c) for 2016-01-01 3am UTC over the California tile. We started with a vanilla ViT (b, e) and tested the effects of a UNet decoder (f), decreased patch size (g), an encoder-decoder bottleneck (h), removing vertical velocity, W, (i), adding boundary conditions (j), and using zero-initialized adaptive layernorms (c, k). Blue-to-orange shading denotes low-to-high values in normalized model units (T2: $[-2.5, 0.1]$; U10: $[-6.5, -2.5]$). Zoom in for details.}
    \label{fig:architecture_ablations}
\end{figure}

\begin{enumerate}
    \item \textbf{Fourier position encoding: +4\%.} We consider ALiBi~\cite{press22alibi}, Fourier~\cite{yang21fourierencoding}, and a learned~\cite{dosovitskiy21vit} position encoding. The Fourier and learned encoding are based on the absolute position of tokens in pixel coordinates whereas the ALiBi encoding (attention with linear biases) is based on the relative distance between tokens. Intuitively, ALiBi's inductive bias towards spatial proximity should help in learning multiscale atmospheric dynamics and inference on larger than 192px fields~\cite{press22alibi}. Nevertheless, an ablation test showed that choosing a Fourier position encoding improved the validation loss by 4\% in comparison to both the ALiBi and the learned encoding. The vanilla ViT architecture that we start the ablation tests with has patch size 8, embedding dimension 1024, depth 24, number of heads 16, and MLP dimension 4096~\cite{dosovitskiy21vit}. We start the ablations with learning rate (lr) 1e-4, no weight decay, and otherwise the same optimizer as the final emulator. The inputs and outputs include vertical velocity, W, as a vertically-resolved prognostic variable, exclude boundary conditions, and are otherwise the same as the final emulator in~\cref{tab:input_output_vars}.
    \item \textbf{Smaller patch size: +8.5\%.} We found that choosing a patch size of 4 instead of 8 improves the validation loss by +8.5\%. The baseline for this ablation is (1.) with Fourier position encoding.
    \item \textbf{CNN Stem and UNet Head: -1.5 to -4\%.} To alleviate the patch artifacts we attempted to smooth them out by introducing a convolutional stem or head. For the CNN stem we followed~\cite{xiao21cnnstem} and for the UNet head we chose a vanilla UNet~\cite{ronneberger15unet}. The CNN stem and UNet head independently worsened the validation loss by 1.5\% and 4\%, respectively. Further, the UNet head introduced new artifacts. The baseline for this ablation is (1.) with Fourier position encoding.
    \item \textbf{Encoder-decoder: +3.5\%.} For this ablation, we split the 24-block vanilla ViT (patch size=8) into a 16-block encoder (patch size=2) and a 12-block decoder (patch size=4), encouraged by the encoder-decoder choice in~\cite{bi23pangu,bodnar25aurora,kossaifi26atlas}. Crucially, the encoder uses input fields that are now bilinearly downsampled by a factor of 4 to help encode larger-scale dynamics. In addition, we introduce a skip connection of the prognostic state at t and static forcings into the decoder to reintroduce the smaller scales, as displayed in~\cref{fig:model_architecture}. We also add a skip connection of the prognostic state at t after the final layer, such that the network learns residuals. While the vanilla ViT uses adaptive layernorm (adaLN) in every block, the encoder-decoder only uses adaLN in the encoder. The number of parameters is 426M (ViT) and 424M (encoder-decoder). Overall, this ablation moderately improved validation loss (+3.5\%), but significantly helped with  patch artifacts, as visible in~\cref{fig:architecture_ablations} (e) vs. (h). With the skip connections, the model training sometimes converged to a persistence forecast, depending on the initial seed, which we alleviated later on by tuning the learning rate and number of warmup epochs. The baseline for this ablation is (1.) with Fourier position encoding.
    \item \textbf{Remove vertical velocity: +7.5 to 17\%.} We noticed that vertical velocity, W, contributed disproportionately strong to the gradients by plotting per-channel training loss. Consequently, removing the vertical velocity from the in- and outputs significantly improved per-channel validation RMSEs across surface and vertical layers (T2 by 12\%, U10 by 7.5\%, V10 by 16\%, Q2 by 17\%, and $\approx$500hPa variables TK-22 by 12\%, U-22 by 7.1\%, V-22 by 11\%, QVAPOR-22 by 11\%, and Z-22 by 15\%). This may be surprising given that W is part of the WRF equations of state and should carry useful information. At the same time, vertical velocity is more stochastic, which likely allocated a significant portion of the gradients into noisy, non-beneficial directions. Other emulators use variable weights, which may have been an alternative solution~\cite{moldovan26aifs}. The baseline for this ablation is (4.) using Fourier encoding and the encoder-decoder.
    \item \textbf{Boundary conditions: +8.3\%.} Now, we add the boundary conditions (BCs) and their time difference into the inputs via cross-attention, as depicted in~\cref{fig:model_architecture}. Overall, using BCs improved validation loss by 8.3\%, which we ablated by first adding BCs-only (+5.3\%) and then the time difference information (+3\%). Adding BCs most strongly impacted mid- to upper-level winds (100-500hPa), improving validation RMSE by 6 to 14\%, which is likely due to their fast movement and associated dependence on weather outside of the emulator's field of view.
    Surface variables were less impacted, with a 1-2\% improvement in Q2, U10, and V10 and no improvement in T2, TSK, and PSFC. The baseline for this ablation is (5.) using Fourier encoding, encoder-decoder, and no W.
    \item \textbf{AdaLN in Decoder: +10\%.} In this ablation, we add adaLN also into each decoder block and reduce the number of blocks in the encoder to 12 and in the decoder to 10. Both configurations have slightly different parameter counts (adaLN 380M and encoder-decoder 424M), but similar GPU memory. Overall, using adaLN in the decoder improved validation loss by 10\% with +1\% in surface RMSEs and +10-15\% in mid- to upper-level RMSEs. However, it slightly worsened patch artifacts (not shown). The baseline for this ablation is (6.) using Fourier encoding, encoder-decoder, no W, BCs, and both using lr 5e-5.
    \item \textbf{AdaLN-zero: +1\%.} Now, we initialize all blocks as identity transforms, as described in~\cite{peebles23dit} and~\cref{sec:architecture}. The new configuration has 10 encoder blocks, 10 decoder blocks, and 386M parameters. The change marginally improved validation loss by 1\% and worsened some upper-level RMSEs (QVAPOR-43 by -9\%), but improved surface RMSEs (Q2 by +8\%, T2 by +6\%) and, most importantly, reduced the patch artifacts across all levels. The baseline for this ablation is (7.) using Fourier encoding, encoder-decoder, no W, BCs, lr 5e-5, and adaLN in the decoder.
\end{enumerate}

\subsection{Extended ablations}\label{app:extended_ablations}
\subsubsection{Variable choice.} Other changes that improved the skill of the emulator were including the land use index and removing vertically-resolved pressure from the prognostic variables. Adding vertically-resolved specific humidity improved surface humidity (Q2 by +5\%) and pressure (PSFC by +5\%) and left most other variables unaffected.

\subsubsection{Time encoding.} Most weather emulators contain an encoding of UTC time. As our emulator is regional and has no latitude or longitude inputs, using UTC time in the inputs would either be ambiguous information or encourage location overfitting. As a regional substitute for UTC time, we consider the solar zenith angle, which is the angle between the sun and each pixel's zenith. In early ablations, we found that including the cosine of the solar zenith angle (coszen) in the inputs improves the validation RMSE of surface temperature (t2) by 2\% and stratospheric geopotential (Z-55) by 8\%, while leaving all other variables mostly unaffected. These gains are modest, but indicate that the emulator already retrieves time information from other inputs such as the difference between two snapshots. As such, the skill improvement was not sufficient to justify the extra requirement of using coszen and we decided to exclude it from the inputs.

\subsubsection{Cross-hemisphere generalization. } To identify whether the emulator learns to generalize across hemispheres, we trained one emulator on the Eastern US and another on the Eastern US and South America (regions shown in~\cref{fig:multi_region_pretrain}). Evaluating both emulators on the held-out California region shows that including South America improves validation loss by 9\%. However, including South America induces a bias towards data in the Southern Hemisphere (the South America domain is four times larger than the Eastern US domain), and to emulators starts to overfit to South America, i.e., the validation loss over California starts to increase while the validation loss over Guayaquil further decreases. This was mostly an issue for 2m surface temperature and surface skin temperature, but also for geopotential, mid-level winds, and surface pressure. We later avoided the overfitting to South America by using the hemisphere flip augmentation. Regarding the full experimental setup for this ablation, both emulators are trained using an encoder-decoder architecture with 12 encoder blocks and 16 decoder blocks, no weight decay, and otherwise use the same setup as the boundary-condition ablation in~\cref{sec:architecture_ablations}. Both emulators use early stopping and no hemisphere flip augmentation, and are evaluated across 2016-01 in California in terms of validation loss. We trained the Eastern US emulator over 2016-02 to 2018-12 and the Eastern US + South America emulator on 2016-01 to 2018-12. We intended to train both emulators over 2016-01 to 2018-12, but do not expect a significant impact of the extra month.

\subsection{Dataloader and compute optimization}\label{app:training_time}

Our training pipeline is optimized while balancing the time for GPU computations and loading the data. Initially, we were limited by the dataloader as our model is relatively small with $\approx$400M parameters. We optimized the dataloader to get a $\approx$40x speed-up in total training time, which consists of:
\begin{itemize}
    \item 2x speed-up from using kerchunk and reading static variables only once. Kerchunk creates and stores a file that contains the path and byte ranges of each chunk, allowing for fast reading of metadata at the beginning of training. We store this reference file using parquet, which resolved an issue with large memory costs and access times using the default json. We used kerchunk for the regional reanalyses and zarr for the boundary conditions. We profiled a 1.1x speed-up when using zarr for the regional reanalyses, but decided against using it due to the lower flexibility in moving and extending the dataset.
    \item 2.5-3x speed-up from creating a preprocessed dataset on disk. In this preprocessed dataset we applied variable harmonization ahead of time. Moreover, we rechunked the regional reanalyses to a horizontal chunk size of 128px, such that, with a tile size 192px, we load in expectation 320px (i.e., $192/128+1=2.5$ chunks) per horizontal axis into memory. The preprocessed dataset also contains only the levels and variables used in training.
    \item 5-15x speed-up from storing the dataset locally. Initially, we trained with datasets in cloud object storage due to the flexibility in variable and level selection. But, by subselecting the variables and levels of interest we can store the data with 2.79TB / year (1.83 for saag-era5 + 0.9 for conus404 + 0.06 for ERA5) and access it via a local parallel file system (GPFS).
\end{itemize}

After all optimizations, when the supercomputer is not busy, our training is GPU-bound and runs at 23 seconds/100 samples. Often, the shared nodes are busier, and the job becomes limited by the GPFS bandwidth, CPU, or other factors, and we achieve a total training throughput of 100 seconds/100 samples.%
In total, we have access to 4 to 8 A100 or H100 GPUs, so we optimized the code to train on a single GPU and use the other GPUs for running ablation experiments. One multi-region pretraining run takes $\approx$800 GPU hours and we used a total of 20-30K GPU hours for the full study. We measured fastest training times with each job using 40 CPUs, using one worker per CPU.

In total we load 10.8GB per 100 samples into memory. For each sample, we load the temporally-stacked 198 prognostic in- and output channels and 138 boundary condition channels. The prognostic channels are chunked to load 320$\times$320px and the BCs are chunked with $183\times320$px. That results in a total of $(198\times320^2 + 138\times183\times320)\times4\,\text{B}\approx108\,\text{MB}$ per sample, or $\sim$10.8GB per 100 samples.

\subsection{Finetuning convergence}\label{app:finetuning_convergence}

\begin{figure}[t]
    \centering
    \includegraphics[width=0.8\linewidth]{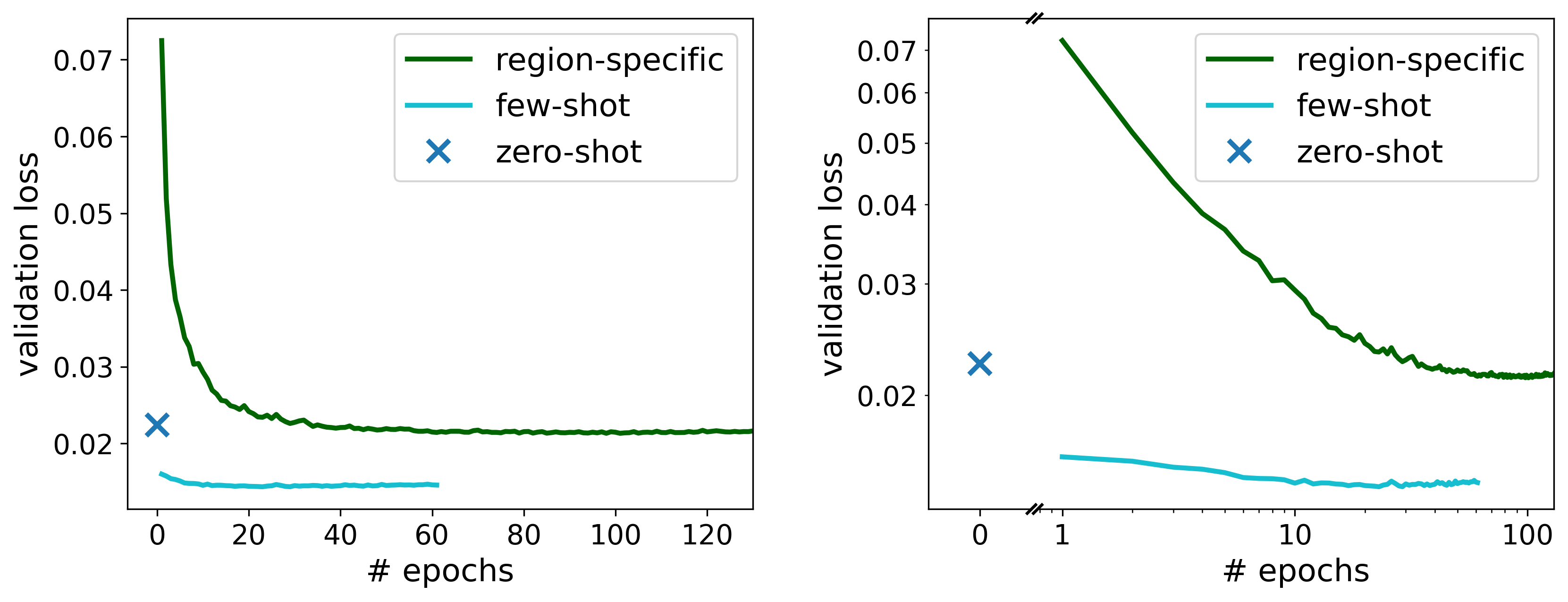}
    \caption{\textbf{Finetuning convergence.} The plots show the validation loss of the region-specific (green) and few-shot (cyan) emulator as they are trained or finetuned on the California tile. For both emulators, one epoch contains every 3hr snapshot in $\approx$3 years (2016-03 to 2018-12) of weather. The few-shot emulator is initialized from the multi-region pretrained emulator, which we plot as zero-shot (blue). The validation loss is the 3hr-ahead forecasting skill.} \label{fig:finetuning_epochs}
\end{figure}

In~\cref{fig:finetuning_epochs} we show the validation loss curves of the 3-year region-specific and 3-year few-shot emulator on California in 2016-01.
The validation loss of both emulators plateaus.
After the first epoch, the few-shot emulator surpasses the final region-specific emulator validation loss (0.025 at epoch 101).

\end{document}